\documentclass{l4dc2027}
\jmlrproceedings{}{Preprint. Under review at L4DC}
\jmlrvolume{}\jmlrpages{}

\title[Predictive Initialization of POMDP Controllers]{Predictive Initialization of Finite-State Controllers for POMDPs}
\usepackage{times}
\usepackage{booktabs}
\usepackage{array}
\usepackage{xcolor}
\usepackage{float}
\usepackage{tikz}
\usetikzlibrary{arrows.meta,calc,positioning}
\definecolor{figink}{HTML}{252A30}
\definecolor{figmuted}{HTML}{626A73}
\definecolor{figblue}{HTML}{2D6B9B}
\definecolor{figbluefill}{HTML}{DCE9F3}
\definecolor{figteal}{HTML}{25836C}
\definecolor{figtealfill}{HTML}{DDEFE8}
\definecolor{figbronze}{HTML}{B07A2E}
\definecolor{figgreyfill}{HTML}{F1F3F5}

\tikzset{
  fig/.style={line width=0.8pt, line join=round, line cap=round},
  figbox/.style={draw, rounded corners=2.5pt, fill=white, line width=0.9pt},
  outstrip/.style={rounded corners=2pt, draw=none},
  flow/.style={-{Latex[length=4pt,width=3.2pt]}, line width=0.85pt},
  train/.style={flow, dash pattern=on 3pt off 2pt},
}

\providecommand{\doi}[1]{\href{https://doi.org/#1}{\nolinkurl{#1}}}
\coltauthor{\Name{Oliver Baumgartner} \Email{obaumgartner@ethz.ch}\\
 \Name{Niklas Schmid} \Email{nikschmid@control.ee.ethz.ch}\\
 \Name{Liam Cregg} \Email{lcregg@control.ee.ethz.ch}\\
 \Name{Kevin Wallington} \Email{kwallington@control.ee.ethz.ch}\\
 \Name{John Lygeros} \Email{lygeros@control.ee.ethz.ch}\\
 \addr Automatic Control Laboratory, ETH Zurich\\
 Physikstrasse 3, 8092 Zurich, Switzerland}

\begin{document}

\maketitle

\begin{abstract}
In partially observable Markov decision processes (POMDPs), optimal
planning requires information from past observations
and actions. To avoid the prohibitive cost of planning over all possible
histories, finite-state controllers compress the history into a small
number of memory states, with the memory-update and action policies
optimized jointly. However, optimizing these policies through policy
iteration can converge to poor local optima, making
performance sensitive to initialization. We address this problem through
predictive initialization: we train a small memory that, together with
the current observation and action, predicts the next observation and
reward. The learned memory provides a compact history representation
to initialize the controller before optimizing it for return. We fit the
memory to simulated trajectories and refine the resulting controller
through policy iteration on the known POMDP, repeating the procedure
with data from improved controllers. In long-horizon robot navigation, our
method achieves higher returns than the belief-based solver FiVI with over
$10\times$ lower planning cost and a stored policy about $5{,}000\times$
smaller.
Out of 22 standard POMDP problems, it matches or exceeds FiVI
on 17, improving returns by up to 21\%, while losing at most 6.3\% on the
remaining five.
\end{abstract}

\begin{keywords}POMDP, finite-state controllers, memory, policy iteration, approximate information states\end{keywords}

\section{Introduction}\label{sec:intro}

In standard Markov decision processes (MDPs), where the agent receives
perfect observations of the environment state at each stage, optimal
policies can be conditioned solely on the current observation. However,
when observations do not uniquely identify the current state, policies
conditioned solely on the current observation can perform poorly.
In such settings, known as partially observable MDPs (POMDPs), past
observations and actions provide additional information about the current
state and can therefore improve decisions.
One way to use this information is to enlarge the MDP state space to include past
observations and actions. This can improve performance over policies
based on the current observation alone, but the number of possible
histories grows exponentially with the number of retained steps.
Alternatively, a belief state summarizes the history as a probability
distribution over possible environment states, maintained through
Bayesian updates using each action and subsequent
observation~\citep{Kurniawati2022}. However, this requires planning over
a continuous belief space whose dimension grows with the number of
environment states. Point-based planners such as
SARSOP~\citep{Kurniawati2008} and FiVI~\citep{Walraven2019} reduce computational
cost by focusing computation on selected reachable beliefs, but nonetheless, these approaches do not
scale beyond small examples.

\begin{figure}[!t]
  \centering
  \input{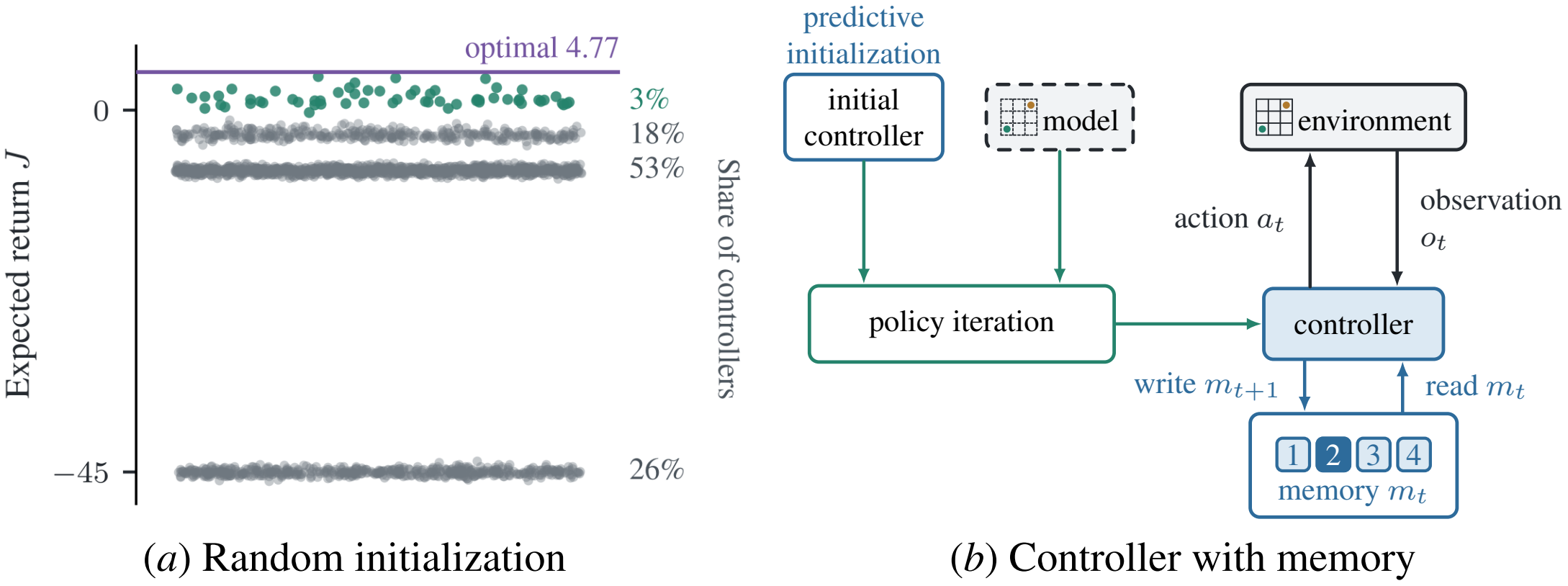}
  \caption{\protect\subfigref{fig:overview-random} Performance of policy iteration on Tiger with randomly
    initialized controllers. Each dot shows the expected return
    after convergence.
    \protect\subfigref{fig:overview-controller} Our proposed method: policy iteration improves a predictively
    initialized controller using the environment model (dashed).
    The controller then acts in the environment, reading and writing its memory.}
  \label{fig:overview}
\end{figure}

A compact alternative is to augment the observation with a small, fixed
memory. In this framework, policies are represented by finite-state
controllers in which both the current memory state and observation
determine the action~\citep{Amato2010}. The control decision itself is
also twofold: there is an action that acts on the environment and a memory
update that selects the next memory state. However, finding an optimal controller within this compact representation is computationally expensive. Approaches based on nonlinear programming~\citep{Amato2010NLP} and parameter
synthesis~\citep{Junges2018} search a space of possible action and memory-update rules that grows rapidly with the number of memory states.
SAYNT~\citep{Andriushchenko2026} makes searching this growing controller space more efficient by interleaving controller search with belief-space exploration. Nevertheless, larger controller spaces remain costly to search.

A more scalable alternative is to improve an existing
controller through local updates~\citep{Poupart2003,Meuleau1999,Toussaint2006}.
However, unlike in standard MDPs, the output process is non-Markovian, making policy-improvement steps interdependent across stages. These improvements can stop at a local optimum, where no change at a single stage improves return, although coordinated changes across several stages might improve performance. The final controller and return can therefore strongly depend on initialization.

Figure~\ref{fig:overview-random} illustrates this dependence on
initialization for Tiger, a seemingly simple two-state
POMDP~\citep{Kaelbling1998}. It shows the results of policy iteration
starting from controllers whose action and memory-update rules are
randomly initialized. After convergence, only 3\% of runs
produce a controller with positive expected return.

In this paper, we introduce predictive initialization, enabling policy
iteration to find high-return finite-state controllers reliably.
Motivated by the approximate information state
framework~\citep{Subramanian2022}, we use simulated trajectories to learn
a fixed-size memory that, together with the current observation and
action, predicts the next observation and reward. We use the learned
model to construct both action and memory-update rules, which policy
iteration jointly refines using the given POMDP model. We repeat this
procedure using exploratory trajectories from improved controllers to
generate subsequent initializations.
Figure~\ref{fig:overview-controller} illustrates our approach.

At equal total CPU allowances, our method achieves comparable or higher
returns than FiVI on 17 of 22 standard POMDP benchmarks, with return gains
of up to 21\%.
With four memory states and 75 CPU seconds, our method attains
88\% of the best observed improvement over memoryless policies,
compared with 77\% for repeated random controller initialization
(Section~\ref{sec:pred-vs-random}). On long-horizon robot navigation, our solver obtains higher
returns even when FiVI receives over $10\times$ the planning budget,
while producing a stored policy about $5{,}000\times$ smaller.
Code and experiment configurations are publicly
available.\footnote{\url{https://github.com/oiver12/predictive-fsc}}

\section{Background and Problem Formulation}\label{sec:problem}

\subsection{Partially Observable Markov Decision Processes}\label{sec:setting}
A finite POMDP is specified by
$(\mathcal S,\mathcal A,\mathcal O,P,Z,r,b_0)$, where
$\mathcal S$, $\mathcal A$ and $\mathcal O$ are finite sets of states,
actions and observations. At each stage $t$, the agent selects an action
$A_t$, receives a reward $R_{t+1}$ with conditional mean
$r(s,a)=\mathbb E[R_{t+1}\mid S_t=s,A_t=a]$, and the system transitions
from state $S_t$ to $S_{t+1}$ according to
\[
  P(s'\mid s,a)=\Pr(S_{t+1}=s'\mid S_t=s,A_t=a).
\]
The agent does not observe
the state directly. Instead, it receives an observation $O_{t+1}$
according to
\[
  Z(o'\mid s',a)=\Pr(O_{t+1}=o'\mid S_{t+1}=s',A_t=a).
\]
The initial state has distribution $b_0$.

Given this POMDP model, we maximize the expected undiscounted return
over $H$ decision steps.
At stage $t\geq1$, the available history of actions and observations is
$H_t=(A_0,O_1,\ldots,A_{t-1},O_t)$.
The agent chooses its action as a deterministic function of this history,
$A_t=\pi_t(H_t)$. We call the
sequence $\pi=(\pi_0,\ldots,\pi_{H-1})$ a history-dependent policy.
Our goal is to find such a policy that maximizes the expected return,
\begin{equation}
  J(\pi)=\mathbb E^\pi\!\left[\sum_{t=0}^{H-1}R_{t+1}\right].
  \label{eq:objective}
\end{equation}

\subsection{Problem statement}\label{sec:controllers}
We represent deterministic policies by finite-state
controllers~\citep{Amato2010} with prescribed memory state space
$\mathcal M=\{1,\ldots,M\}$ and a fixed initial memory node
$m_0\in\mathcal M$. At each stage $t=1,\ldots,H-1$, given the current
memory node $m_t$ and observation $o_t$, the controller selects a control
action and the next memory node:
\begin{equation}
  a_t=\lambda_t(m_t,o_t),
  \qquad
  m_{t+1}=\eta_t(m_t,o_t),
  \label{eq:controller}
\end{equation}
Here, $\lambda_t:\mathcal M\times\mathcal O\to\mathcal A$ is the action
map and $\eta_t:\mathcal M\times\mathcal O\to\mathcal M$ is the
memory-update map. Both maps are stage-dependent to account for the
finite horizon. At $t=0$, no observation is available, so a separate
controller entry selects the initial action $a_0$ and next memory node
$m_1$ from $m_0$.

We denote the class of policies represented by these controllers by
$\Pi$. Given the POMDP, horizon $H$, and number of memory nodes $M$,
our problem is
\begin{equation}
  \pi^\star\in\operatorname*{argmax}_{\pi\in\Pi}J(\pi).
  \label{eq:controller-optimization}
\end{equation}

\section{Method}\label{sec:method}

Our method, memory-augmented policy optimization (MAPO), alternates between learning predictive memory
and improving the resulting controller through policy iteration. We first
formulate policy iteration with memory and explain its sensitivity to
initialization (Section~\ref{sec:memory-pi}). We then motivate our predictive
initialization using the approximate information state framework
(Section~\ref{sec:ais}). Section~\ref{sec:em} describes the learning
procedure, and Section~\ref{sec:extract} explains controller construction
and the complete iterative search.

\subsection{Policy iteration with memory}\label{sec:memory-pi}
Memoryless policy iteration (MPI)~\citep{Zuijlen2025} improves a
deterministic memoryless policy one stage at a time, updating the
decision rule at that stage while holding the decision rules at all
other stages fixed. For each observation, it compares actions
assuming that the current policy is followed at all later stages. It
chooses the action with the highest expected return, averaging over the
possible states given that observation under the current policy.
Each update cannot decrease the expected return, even though the
observation process is generally non-Markov. MPI therefore provides
a way to improve policies directly in the observation space without
planning over beliefs. Policy iteration stops when no change at a single
stage improves the return, although joint changes across several stages
may still increase performance. The MPI update and its monotonicity argument are recalled
in Appendix~\ref{app:mpi}.

To apply MPI to controllers with memory, we augment the POMDP with the
current memory node:
\[
  \widetilde{\mathcal S}=\mathcal S\times\mathcal M,\qquad
  \widetilde{\mathcal O}=\mathcal O\times\mathcal M,\qquad
  \widetilde{\mathcal A}=\mathcal A\times\mathcal M.
\]
The agent receives $(o_t,m_t)$ and selects $(a_t,m_{t+1})$, specifying
both a control action and the next memory node. The memory update is
deterministic, and the current memory node is fully observed, with fixed
initial node $m_0$. The environment dynamics and rewards remain unchanged.
Applying MPI to this augmented POMDP jointly improves control actions and
memory updates.

\subsection{Predictive memory}\label{sec:ais}

As illustrated in Figure~\ref{fig:overview-random}, the final expected return
obtained by policy iteration depends strongly on the initial policy.
Intuitively, under a randomly initialized controller, the augmented
observation $(o_t,m_t)$ generally remains non-Markov: different histories
leading to the same observation and memory node can imply different
distributions of the next observation and reward. Together with the
local nature of policy iteration, this helps explain the initialization
dependence. Memory that supplements the current observation with information useful for
predicting future observations and rewards may therefore provide a
better starting point for policy iteration.

The approximate information state (AIS) framework provides a formal
basis for this predictive criterion~\citep{Subramanian2022}.
Consider a policy $\pi$ generating an observation--action history $h_t$,
and let $z_t$ be a recursively maintained summary of that history.
Given $z_t$ and any candidate action $a_t\in\mathcal A$, we predict the
expected next reward using $\widehat r_t(z_t,a_t)$ and the
next-observation distribution using $\widehat p_t(\cdot\mid z_t,a_t)$.
The AIS framework requires the errors
of these predictions relative to those based on the full history to be
bounded uniformly over histories and actions:
\begin{align}
  \left|\mathbb E[R_{t+1}\mid h_t,a_t]
    -\widehat r_t(z_t,a_t)\right|&\leq\varepsilon_t,
    \label{eq:ais-reward}\\
  D_{\mathrm{TV}}\!\left(
    \Pr(O_{t+1}\mid h_t,a_t),\widehat p_t(\cdot\mid z_t,a_t)
  \right)&\leq\delta_t.
    \label{eq:ais-observation}
\end{align}
Here, $\varepsilon_t$ bounds the reward prediction error, while
$\delta_t$ bounds the observation prediction error in total variation
distance.

To apply AIS to our setting, we use $z_t=(o_t,m_t)$. The AIS framework shows that,
when these conditions hold, dynamic programming on the augmented
observation space $\mathcal O\times\mathcal M$ yields a
policy whose loss relative to optimal full-history planning is bounded
in terms of the prediction errors~\citep[Theorem~9]{Subramanian2022}.
This motivates our predictive initialization objective.
We use these predictive criteria to guide the initialization of memory
and, in turn, the initial policy.

\subsection{Learning the predictive model}\label{sec:em}

We want memory that satisfies the predictive conditions of \eqref{eq:ais-reward} and \eqref{eq:ais-observation}. However, these conditions involve predictions conditioned on the full history, and checking the conditions for every possible history becomes computationally infeasible as the number of histories grows exponentially with the horizon. So instead of enforcing these conditions for every history, we use a surrogate objective that encourages accurate prediction of the next observation and
reward on sampled exploratory histories. Motivated by the cross-entropy
approach of~\citet[Sec.~6.1.1]{Subramanian2022}, we fit memory updates and
predictors to maximize the log-likelihood of the observations and rewards
recorded in the trajectories.

Concretely, we fix the number of memory states to $M$ and treat the memory
sequence along each sampled trajectory as latent. We jointly learn stochastic
memory transitions and observation and reward emissions. We later convert the learned transitions into
deterministic memory updates for the controller. We assume that the next memory state, observation, and
reward are conditionally independent given the current memory state,
observation, and action. Since we consider finite POMDPs, we can represent these probabilities by three tables shared across stages:
\begin{equation}
  B(m_{t+1}\mid m_t,o_t,a_t),\qquad
  E^O(o_{t+1}\mid m_t,o_t,a_t),\qquad
  E^R(r_{t+1}\mid m_t,o_t,a_t).
  \label{eq:predictive-tables}
\end{equation}

To learn these tables, we collect a dataset
$\mathcal D=\{\tau^{(i)}\}_{i=1}^N$ of exploratory trajectories sampled
from the current controller, where each trajectory records actions,
observations, and rewards:
\[
  \tau^{(i)}=(a_0^{(i)},o_1^{(i)},r_1^{(i)},\ldots,
    a_{H-1}^{(i)},o_H^{(i)},r_H^{(i)}).
\]
We seek tables that maximize the total log-likelihood of the recorded
observations and rewards. At each stage, the current observation and
action from the sampled trajectory serve as inputs, while the next
observation and reward are the prediction targets. Motivated by the prediction targets in \eqref{eq:ais-reward} and \eqref{eq:ais-observation}, we treat the recorded actions as fixed inputs. Given the three tables, the probability of the recorded observations and rewards is:
\begin{equation}
  P(\tau)=\sum_{\substack{(m_1,\ldots,m_H)\\\in\mathcal M^H}}\prod_{t=0}^{H-1}
  B(m_{t+1}\mid m_t,o_t,a_t)\,
  E^O(o_{t+1}\mid m_t,o_t,a_t)\,
  E^R(r_{t+1}\mid m_t,o_t,a_t).
  \label{eq:trajectory-likelihood}
\end{equation}
The sum ranges over all possible latent memory sequences, with the initial
memory $m_0$ fixed.
We seek tables that maximize the total log-likelihood
$\sum_{\tau\in\mathcal D}\log P(\tau)$ using
\textbf{E}xpectation--\textbf{M}aximization (EM), following~\citet{Bengio1996}.
EM alternates between inferring the posterior distribution over memory
sequences under the current tables (E-step) and updating the tables from
the resulting expected transition and emission counts (M-step)
(see Appendix~\ref{app:em} for the concrete updates). Together, these steps
increase the total log-likelihood until convergence, but are not guaranteed
to find a global optimiser. We denote the resulting fitted tables by
$(\widehat B,\widehat E^O,\widehat E^R)$ and use them to construct a
starting controller for policy iteration (Section~\ref{sec:extract}).

\subsection{Controller construction and iterative search}\label{sec:extract}

We extract a deterministic controller for policy iteration by replacing each learned
stochastic memory transition with its most likely successor,
\begin{equation}
  g(m,o,a)\in\operatorname*{argmax}_{m'}\widehat B(m'\mid m,o,a).
  \label{eq:predictive-routing}
\end{equation}
We then choose actions by backward induction in the learned model.
The expected reward is $\bar r(m,o,a)=\sum_r r\,\widehat E^R(r\mid m,o,a)$.
With $\widehat V_H(\cdot)=0$, we compute
\begin{align}
  \widehat Q_t(m,o,a)
  &=\bar r(m,o,a)
    +\sum_{o'}\widehat E^O(o'\mid m,o,a)\,
      \widehat V_{t+1}\!\left(g(m,o,a),o'\right),
    \label{eq:predictive-q}\\
  \widehat V_t(m,o)&=\max_a\widehat Q_t(m,o,a).
    \label{eq:predictive-value}
\end{align}
Putting this together, the controller in \eqref{eq:controller} used as a
starting point for policy iteration is given by
\begin{equation}
  \lambda_t(m,o)\in\operatorname*{argmax}_a\widehat Q_t(m,o,a),
  \qquad
  \eta_t(m,o)=g\!\left(m,o,\lambda_t(m,o)\right),
  \label{eq:predictive-controller}
\end{equation}
Policy iteration then evaluates and jointly updates both tables on the known
POMDP.

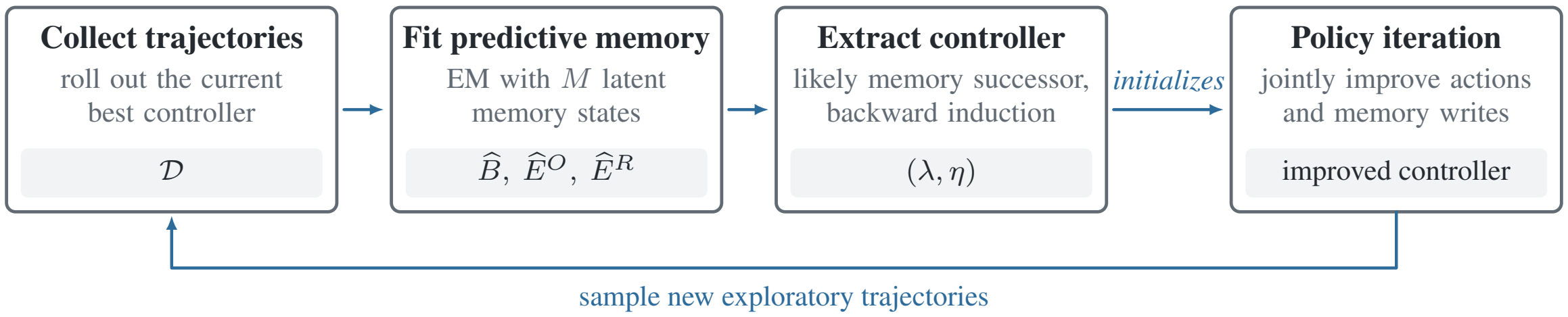
\begin{figure}[!htb]
  \centering
  \begin{tikzpicture}[fig]
  \pgfmathsetlengthmacro{\gap}{0.035\linewidth}
  \pgfmathsetlengthmacro{\gapinit}{0.08\linewidth}%
  \pgfmathsetlengthmacro{\bw}{(\linewidth - 2*\gap - \gapinit - 1pt)/4}
  \def\bh{2.0cm}
  \newcommand{\pipestep}[4]{%
    \draw[figbox, draw=figmuted] (#1, 0) rectangle ++(\bw, \bh);
    \node[font=\footnotesize\bfseries, text=figink, anchor=base, inner sep=0pt] at ($(#1, 0) + (0.5*\bw, 1.6cm)$) {#2};
    \node[font=\scriptsize, text=figmuted, align=center, text width=\bw, inner sep=0pt, anchor=north]
      at ($(#1, 0) + (0.5*\bw, 1.42cm)$) {#3};
    \fill[outstrip, fill=figgreyfill] ($(#1, 0) + (0.14cm, 0.14cm)$) rectangle ($(#1, 0) + (\bw - 0.14cm, 0.62cm)$);
    \node[font=\scriptsize, text=figink, anchor=base, inner sep=0pt] at ($(#1, 0) + (0.5*\bw, 0.31cm)$) {#4};
  }
  \pgfmathsetlengthmacro{\xa}{0pt}
  \pgfmathsetlengthmacro{\xb}{\bw + \gap}
  \pgfmathsetlengthmacro{\xc}{2*\bw + 2*\gap}
  \pgfmathsetlengthmacro{\xd}{3*\bw + 2*\gap + \gapinit}

  \pipestep{\xa}{Collect trajectories}
    {roll out the current\\best controller}{$\mathcal D$}
  \pipestep{\xb}{Fit predictive memory}
    {EM with $M$ latent\\memory states}{$\widehat B,\ \widehat E^{O},\ \widehat E^{R}$}
  \pipestep{\xc}{Extract controller}
    {likely memory successor,\\backward induction}{$(\lambda,\eta)$}
  \pipestep{\xd}{Policy iteration}
    {jointly improve actions\\and memory writes}{improved controller}

  \def\ym{1.0cm}
  \draw[flow, figblue] (\xa + \bw + 2pt, \ym) -- (\xb - 2pt, \ym);
  \draw[flow, figblue] (\xb + \bw + 2pt, \ym) -- (\xc - 2pt, \ym);
  \draw[flow, figblue] (\xc + \bw + 2pt, \ym) -- (\xd - 2pt, \ym)
    node[midway, above=1pt, font=\scriptsize\itshape, text=figblue] {initializes};

  \draw[flow, figblue] (\xd + 0.5*\bw, 0) -- ++(0, -0.55cm) -| (\xa + 0.5*\bw, -1pt)
    node[pos=0.25, below=1pt, font=\scriptsize, text=figblue] {sample new exploratory trajectories};
\end{tikzpicture}
  \caption{Overview of MAPO: predictive memory initialization and
    policy iteration, repeated with new exploratory trajectories.}
  \label{fig:method}
\end{figure}

Figure~\ref{fig:method} summarizes the complete MAPO procedure. We collect
exploratory trajectories from the best controller found so far and fit the
predictive tables $(\widehat B,\widehat E^O,\widehat E^R)$ by EM. From these
tables, we select memory successors using \eqref{eq:predictive-routing},
compute action values by backward induction using
\eqref{eq:predictive-q}--\eqref{eq:predictive-value}, and construct the
controller using \eqref{eq:predictive-controller}. Policy iteration then
jointly improves its actions and memory updates on the known POMDP
(Section~\ref{sec:memory-pi}). We sample new exploratory trajectories and
repeat until the computation budget is exhausted.

\section{Experiments}\label{sec:experiments}
\raggedbottom

We ask whether predictive initialization helps policy iteration more than
repeated random initialization when all computation is counted (Section~\ref{sec:pred-vs-random}),
whether the complete search is competitive with established solvers
(Section~\ref{sec:baselines}), and how the method scales to larger state
spaces and longer planning horizons in robot navigation
(Section~\ref{sec:navigation}).

\subsection{Predictive versus random initialization}\label{sec:pred-vs-random}

We compare predictive initialization against random initialization, both
followed by policy iteration (PI; Section~\ref{sec:memory-pi}). We use
22 standard POMDP benchmarks (Table~\ref{tab:benchmarks}) with
$M\in\{2,4,8,16\}$ and four independent runs per setting. Returns are
evaluated exactly (Appendix~\ref{app:setup}). The benchmarks range from
2 to 401 states, 2 to 12 actions, and 1 to 28 observations
(Table~\ref{tab:benchmark-details}). For MAPO, we count all computation: trajectory sampling, predictive model
fitting, controller extraction, and policy iteration. For the
random-initialization baseline, which only requires initialization and policy
iteration, we allow multiple restarts to compare performance at equal compute. To aggregate performance
across benchmarks with different reward scales, we use a normalized score
that assigns 0\% to the best memoryless return found and 100\% to the best
return found by any evaluated method on each benchmark. We define this memory benefit as
\begin{equation}
  \beta(\pi)=\frac{J(\pi)-J_{\mathrm{memoryless}}}
    {J_{\mathrm{best}}-J_{\mathrm{memoryless}}},
  \label{eq:memory-benefit}
\end{equation}
Here, $J_{\mathrm{memoryless}}$ is the highest return achieved by policy
iteration from randomly initialized memoryless controllers on that benchmark,
and $J_{\mathrm{best}}$ is the highest return obtained by MAPO, randomly
initialized policy iteration, FiVI, or SAYNT on that benchmark. Negative
scores mean a lower return than the best memoryless controller found. For each method and memory size, we combine the scores from all benchmarks
and four runs. We report their interquartile mean (IQM), the mean of the
middle 50\% of scores, a robust aggregate proposed for reinforcement-learning
benchmarks with few runs per task~\citep{Agarwal2021}.

\begin{figure}[!htb]
  \centering
  \input{figures/latex/initialization}
  \caption{Predictive versus random initialization. \protect\subfigref{fig:init-single} Memory benefit from one initialization followed by policy
    iteration. \protect\subfigref{fig:init-equal-compute} Memory benefit after 75 CPU seconds per memory size.
    \protect\subfigref{fig:init-anytime} Anytime memory benefit at $M=4$. All panels: IQM across
    benchmarks.}
  \label{fig:init}
\end{figure}

We first compare one predictive initialization with one random
initialization, each followed by policy iteration (Figure~\ref{fig:init-single}).
Predictive initialization achieves a higher IQM memory benefit at all
tested memory sizes. For example, with four memory states, it reaches
30.5\%, compared with $-8.6\%$ for random initialization. Despite its
additional cost, MAPO reaches 88\% memory benefit after 75 CPU seconds
with four memory states, compared with 77\% for the
random-initialization baseline (Figure~\ref{fig:init-equal-compute}).
Figure~\ref{fig:init-anytime} shows the upfront cost: the baseline leads
for the first 6 seconds, after which MAPO overtakes it
and stays ahead.
These aggregate results mask differences across benchmarks: MAPO and
the random-initialization baseline perform similarly on some tasks, while MAPO performs
substantially better on others (Figure~\ref{fig:benchmark-anytime}).

\begin{table}[!htb]
  \centering
  \caption{Expected returns at equal CPU budgets, with policy storage in
    kB in parentheses (Appendix~\ref{app:policy-storage}). MAPO: four-run
    means. Bold: returns within 0.1\% of the highest return in each row.
    $\times$: no solution.}
  \label{tab:benchmarks}
  \scriptsize
  \setlength{\tabcolsep}{2pt}
  \resizebox{\linewidth}{!}{%
  \begin{tabular}[!h]{@{}lrrrr@{}}
    \toprule
    Benchmark & $H$ & MAPO (kB) & FiVI (kB) & SAYNT (kB) \\
    \midrule
1d               & 12 & \textbf{3.92} (0.16) & 3.91 (1.4) & \textbf{3.92} (1.4) \\
1d noisy         & 12 & \textbf{3.65} (0.18) & \textbf{3.65} (2.1) & \textbf{3.65} (2.5) \\
4x3              & 20 & \textbf{1.93} (1.4) & \textbf{1.94} (25.0) & 0.95 (2.7) \\
4x4              & 20 & \textbf{3.74} (0.25) & \textbf{3.74} (18.2) & \textbf{3.74} (1.2) \\
4x5x2            & 30 & 3.39 (1.4) & \textbf{3.43} (571) & \textbf{3.43} (14.4) \\
Aloha10          & 30 & \textbf{96.96} (0.88) & \textbf{97.05} (1055) & 80.50 (3.1) \\
Bridge repair    & 20 & $\mathbf{-5530.8}$ (0.38) & $\mathbf{-5530.8}$ (2.6) & $-8007.4$ (2.5) \\
Cheese           & 20 & \textbf{3.54} (0.27) & \textbf{3.54} (13.9) & \textbf{3.54} (6.6) \\
Hallway          & 30 & \textbf{1.55} (9.8) & 1.53 (2309) & $\times$ \\
Hallway2         & 30 & \textbf{0.69} (7.9) & 0.57 (2845) & $\times$ \\
Line4 two goals  & 12 & \textbf{0.47} (0.02) & \textbf{0.47} (2.2) & \textbf{0.47} (0.47) \\
    \bottomrule
  \end{tabular}\hspace{1.2em}\begin{tabular}[!h]{@{}lrrrr@{}}
    \toprule
    Benchmark & $H$ & MAPO (kB) & FiVI (kB) & SAYNT (kB) \\
    \midrule
Milos            & 30 & 177.6 (3.7) & \textbf{188.4} (971) & 61.45 (5.2) \\
Mini hall 2      & 20 & \textbf{2.74} (0.86) & \textbf{2.74} (21.6) & \textbf{2.74} (8.1) \\
MIT              & 30 & \textbf{0.99} (13.0) & 0.87 (8185) & $\times$ \\
Parr95           & 20 & 7.50 (0.23) & \textbf{8.00} (5.2) & \textbf{8.00} (1.7) \\
Shuttle          & 20 & \textbf{32.81} (0.38) & \textbf{32.81} (12.3) & 32.09 (4.2) \\
Tiger            &  8 & \textbf{4.77} (0.17) & \textbf{4.77} (0.98) & \textbf{4.77} (1.1) \\
Stand-Tiger      &  8 & 13.93 (0.20) & \textbf{14.03} (2.0) & \textbf{14.03} (1.9) \\
Tiger grid       & 30 & \textbf{3.29} (7.9) & 2.84 (858) & $\times$ \\
T-maze           & 15 & \textbf{4.00} (0.11) & \textbf{4.00} (106) & \textbf{4.00} (2.7) \\
RS(4,4)          & 20 & \textbf{29.88} (0.70) & 29.85 (5916) & $-15.67$ (1.5) \\
RS(5,4)          & 23 & 29.45 (1.1) & \textbf{29.68} (13876) & 0.62 (1.8) \\
    \bottomrule
  \end{tabular}%
  }
\end{table}

\subsection{Comparison with FiVI and SAYNT}\label{sec:baselines}

We compare against FiVI~\citep{Walraven2019}, a belief-based
finite-horizon solver, and SAYNT~\citep{Andriushchenko2026}, a leading
method for synthesizing finite-state controllers for reachability and
undiscounted reward objectives without a fixed horizon. We adapt SAYNT
to our finite horizon by adding the stage to the state and observation.
We compare expected returns on the same 22 benchmarks at equal total CPU
allowances. Each solver receives 450 CPU seconds per run, or 1,800 for
Hallway, MIT, and RockSample, including memory-size selection for MAPO
(Appendix~\ref{app:setup}).

MAPO matches or exceeds the best return obtained by FiVI or SAYNT on
17 of 22 benchmarks, using a 0.1\% tolerance, and is strictly best on
five (Table~\ref{tab:benchmarks}).
Compared with FiVI, returns improve by 21\% on Hallway2, 15\% on MIT
and 16\% on Tiger grid, using 16 memory states. FiVI performs better
on five benchmarks, with the largest relative deficit of 6.3\% on
Parr95.

\begin{figure}[!htb]
  \centering
  \input{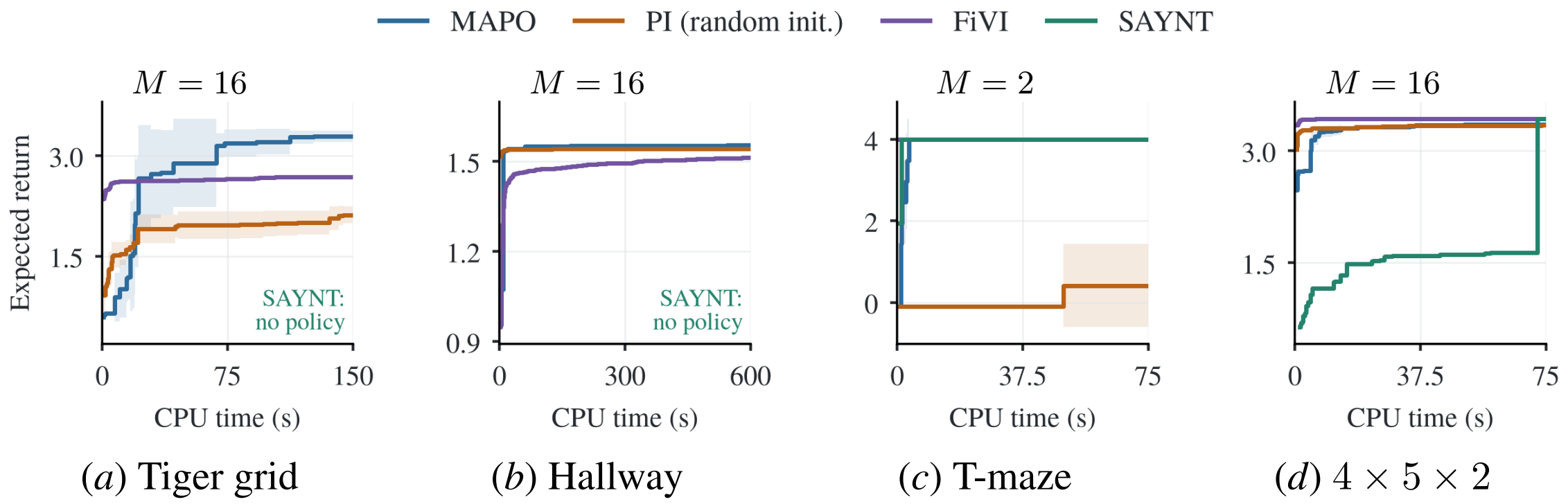}
  \caption{Expected return versus CPU time. MAPO and PI (random init.): four-run mean $\pm$
    one standard deviation, excluding memory-size selection.
    FiVI/SAYNT: one run each. Time windows: Appendix~\ref{app:setup}.}
  \label{fig:benchmark-anytime}
\end{figure}

Figure~\ref{fig:benchmark-anytime} illustrates the computation tradeoff.
MAPO overtakes FiVI and the random-initialization baseline on Tiger
grid, and the two initialization methods perform similarly on Hallway. On T-maze, only MAPO
reaches the return of FiVI and SAYNT. Across benchmarks, FiVI's policies
require a median of 82 times as much storage as MAPO's controllers
(Table~\ref{tab:benchmarks}; Appendix~\ref{app:policy-storage}).
The following navigation experiment shows that these gaps in performance
and storage requirements can widen as the state and observation spaces grow.

\FloatBarrier
\subsection{Robot navigation}\label{sec:navigation}

We use robot navigation to examine how MAPO scales to larger state spaces
and longer planning horizons. We adapt the GPS-denied navigation example of
\citet[Section~2.2]{Kurniawati2022} to a finite horizon. A robot starts at
the known cell $(1,1)$ of a $W\times W$ grid and must reach the goal
$(W-1,W-1)$ within $H$ steps. The map, including beacon locations and
hazard cells, is known to the planner, but the robot's position is not
directly observed during navigation.

Each move goes in the intended direction
with probability 0.8 and to either perpendicular side with probability 0.1.
Two beacons report the robot's Manhattan distance up to range $k$,
and ``out of range'' otherwise. Each reading is
correct with probability 0.95 (Appendix~\ref{app:navigation-definition}).
Each step costs 1, traversable hazard cells incur an additional cost of
10, and reaching the goal yields 100 and ends the episode. A controller
that avoids hazards but never reaches the goal therefore returns $-H$.
The sparse, delayed goal reward requires the controller to coordinate
its actions over many stages. We evaluate a $20\times20$ grid with $H=76$ and $k\in\{1,3\}$, and a
$16\times16$ grid with $H=60$ and $k=3$ (Table~\ref{tab:navigation}).

With a planning budget of 600 CPU seconds per run, all four MAPO runs on
the $20\times20$ grid with beacon range 3 produce controllers that reach
the goal with probability above 0.999, with a mean return of 10.1. The
random-initialization baseline returns $-76$ in all four runs
(Table~\ref{tab:navigation}). FiVI returns no policy within 600 seconds
and achieves an expected return of 6.61 after two hours, with a policy
requiring about 5,000 times as much storage as MAPO's controller
(Appendix~\ref{app:policy-storage}).
On the smaller $16\times16$ grid with horizon $H=60$, the
random-initialization baseline also reaches the goal and nearly matches
MAPO's expected return. This suggests that
predictive initialization becomes important as the grid grows and the
reward is delayed further.

\begin{figure}[!htb]
  \centering
  \includegraphics{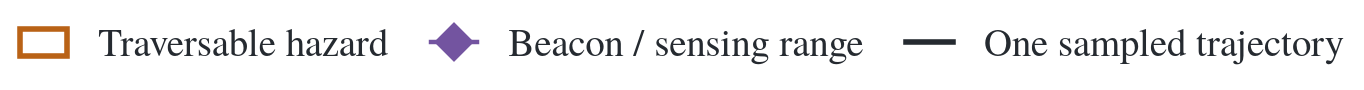}\par\smallskip
\newsavebox{\navigationbehaviorbox}
\sbox{\navigationbehaviorbox}{%
  \begin{minipage}[b]{0.62\linewidth}
    \centering
    \begin{tabular}{@{}c@{\hspace{0.02\linewidth}}c@{}}
      {\footnotesize MAPO} & {\footnotesize Random initialization} \\
      \includegraphics[width=0.48\linewidth]{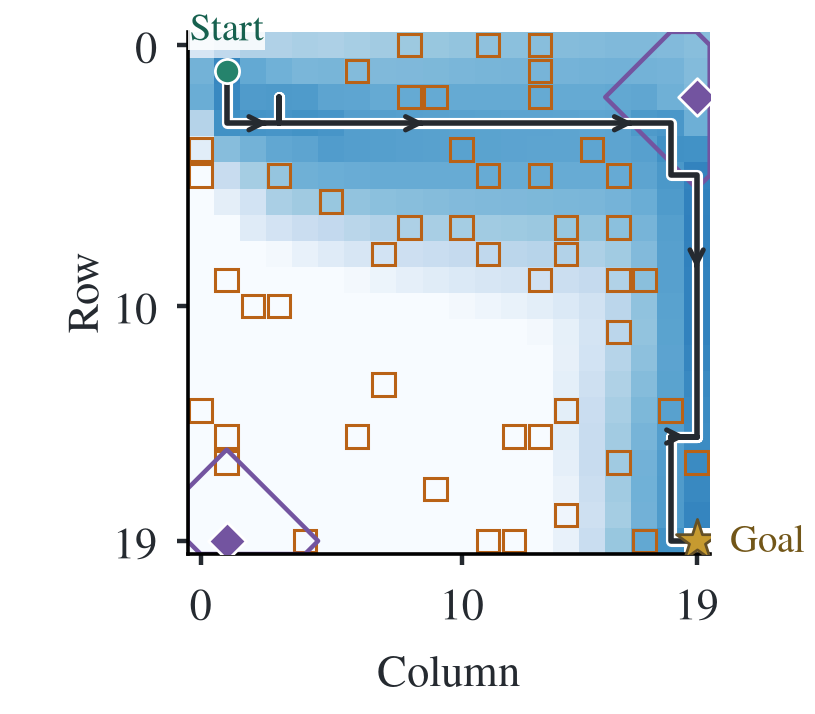} &
      \includegraphics[width=0.48\linewidth]{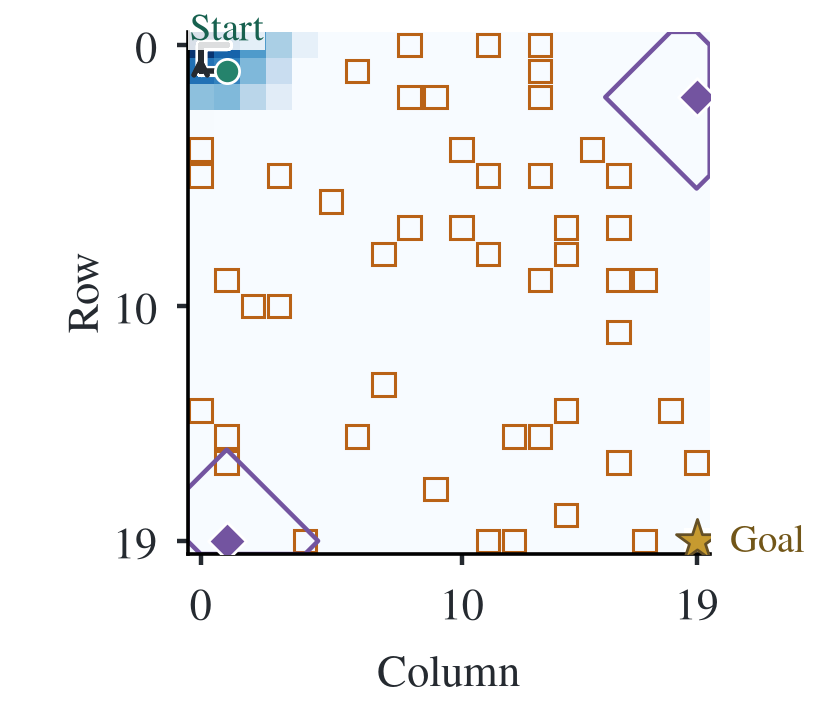}
    \end{tabular}\endgraf\smallskip
    \includegraphics{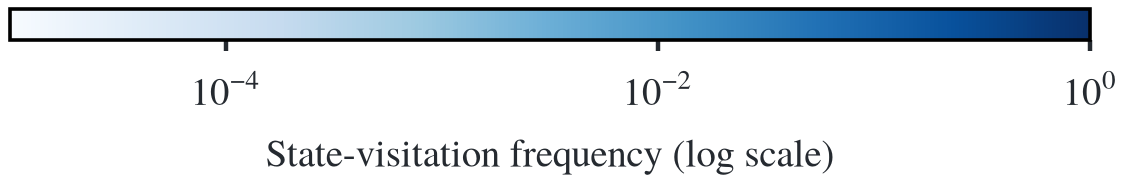}
  \end{minipage}%
}
\subfigure[Controller behavior][b]{%
  \usebox{\navigationbehaviorbox}%
  \label{fig:navigation-behavior}%
}\hfill
\subfigure[Search over time][b]{%
  \begin{minipage}[b][\dimexpr\ht\navigationbehaviorbox+\dp\navigationbehaviorbox\relax][t]{0.36\linewidth}
    \centering
    \vspace{0pt}
    {\footnotesize\strut\endgraf}
    \includegraphics[width=\linewidth]{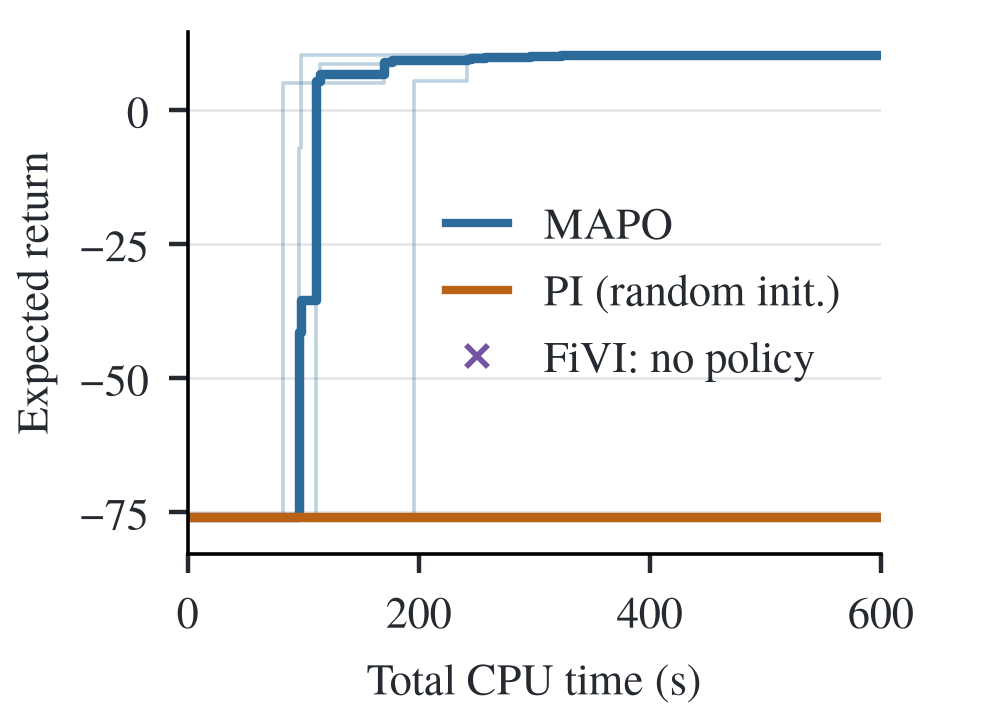}
  \end{minipage}%
  \label{fig:navigation-anytime}%
}

  \caption{Navigation ($k=3$). \protect\subfigref{fig:navigation-behavior} Normalized pre-goal occupation and
    sample paths. \protect\subfigref{fig:navigation-anytime} Expected return of the best controller so far for four seeds
    (thick: median).}
  \label{fig:navigation}
\end{figure}

Figure~\ref{fig:navigation-behavior}, left map, shows the predictive controller heading to the
upper-right beacon to localize and then following the right boundary.

\begin{table}[!t]
  \centering
  \small
  \caption{Navigation returns after 600 CPU seconds; extended FiVI: two
    hours (Appendix~\ref{app:setup}). MAPO/PI: four-seed means $\pm$
    standard deviations with $M=4$. Policy storage
    in kB is given in parentheses (Appendix~\ref{app:policy-storage}).
    PI uses random initialization.
    $\times$: no policy within budget.}
  \label{tab:navigation}
  \setlength{\tabcolsep}{6pt}
  \renewcommand{\arraystretch}{1.15}
  \resizebox{\linewidth}{!}{%
  \begin{tabular}{lrrrrrrr}
    \toprule
    Grid & $k$ & $H$ & Memoryless (kB) & MAPO (kB) & PI (kB) & FiVI (kB) & FiVI 2\,h (kB) \\
    \midrule
    20$\times$20 & 3 & 76 & $-38.69$ $\pm$ 43.48 (3.8) & 10.10 $\pm$ 0.18 (15.0) & $-76.00$ $\pm$ 0.00 (15.0) & $\times$ & 6.61 (71570) \\
    20$\times$20 & 1 & 76 & $-13.95$ $\pm$ 41.40 (1.4) & 8.18 $\pm$ 0.37 (5.4) & $-76.00$ $\pm$ 0.00 (5.4) & 6.28 (98136) & 7.73 (70336) \\
    16$\times$16 & 3 & 60 & 33.32 $\pm$ 0.05 (3.0) & 34.33 $\pm$ 0.05 (11.8) & 34.19 $\pm$ 0.10 (11.8) & 30.26 (22918) & 32.16 (26928) \\
    \bottomrule
  \end{tabular}%
  }
\end{table}

\FloatBarrier
\flushbottom
\section{Discussion and Conclusion}\label{sec:discussion}

MAPO combines predictive memory initialization with policy iteration to
produce compact finite-state controllers for finite-horizon POMDPs.
Across standard benchmarks, predictive initialization improves returns
over repeated random initialization at equal computation. The navigation
experiments demonstrate its strongest benefit: MAPO finds successful
controllers where random initialization fails, while outperforming FiVI
with substantially less planning computation and policy storage. These
results show that predictive initialization can substantially improve
the returns obtained by policy iteration.

The predictive objective does not necessarily preserve the information
most useful for control. With limited memory, it can favor predicting
repeated, task-irrelevant observations over retaining information needed
for later decisions, as illustrated by the distractor T-maze
(Appendix~\ref{app:distractor-tmaze}). Nevertheless, the experiments
demonstrate predictive initialization as an effective practical approach
to optimizing compact controllers.

\subsection*{Generative AI Use}
Generative AI was used for language editing and LaTeX formatting.
Claude (Anthropic) provided suggestions for speeding up parts of the code.
The authors remain responsible for the accuracy and integrity of the work.

\bibliography{references}

\appendix

\section{Algorithm details}

\subsection{Predictive model and EM}\label{app:em}

We give the forward--backward recursions and EM updates for the trajectory
likelihood in \eqref{eq:trajectory-likelihood}, using the probability tables
in \eqref{eq:predictive-tables}. At EM iteration $k$, the current model
parameters are $\theta^{(k)}=(B^{(k)},E^{O,(k)},E^{R,(k)})$.
The E-step computes posterior probabilities under these parameters, and
the M-step updates the tables to obtain $\theta^{(k+1)}$.
Write $u_t=(o_t,a_t)$ for $t\geq1$ and
$u_0=a_0$ for the separate first-step matrices. In the E-step, we seek
to compute the posterior probabilities of memory states and transitions
for each trajectory $i$:
\begin{align}
  \gamma_t^{(i)}(m)
    &=\Pr_{\theta^{(k)}}(M_t=m\mid\tau^{(i)}),\\
  \xi_t^{(i)}(m,m')
    &=\Pr_{\theta^{(k)}}(M_t=m,M_{t+1}=m'\mid\tau^{(i)}),
\end{align}
with fixed initial memory $M_0=m_0$ and actions treated as inputs.
We compute these probabilities using the forward--backward recursions below.
For one trajectory, suppress the index $i$ and set
$y_t=(o_{t+1},r_{t+1})$. All kernels below are evaluated at the current
parameters $\theta^{(k)}$, with
$E(y_t\mid m,u_t)=E^O(o_{t+1}\mid m,u_t)E^R(r_{t+1}\mid m,u_t)$
and separate first-step matrices at $t=0$. The forward variable
$\alpha_t(m)$ is the joint likelihood of $M_t=m$ and $y_{0:t}$;
the backward variable $\beta_t(m)$ is the likelihood of
$y_{t+1:H-1}$ conditional on $M_t=m$.
Starting from the boundary conditions below, we compute $\alpha_t$ recursively
forward in time and $\beta_t$ recursively backward in time using:
\begin{align}
  \alpha_{t+1}(m')&=E(y_{t+1}\mid m',u_{t+1})
    \sum_m\alpha_t(m)B(m'\mid m,u_t),\\
  \beta_t(m)&=\sum_{m'}B(m'\mid m,u_t)
    E(y_{t+1}\mid m',u_{t+1})\beta_{t+1}(m'),
\end{align}
for $t=0,\ldots,H-2$, with
$\alpha_0(m)=\mathbf{1}\{m=m_0\}E(y_0\mid m_0,u_0)$ and
$\beta_{H-1}(m)=1$.
The trajectory likelihood is $Z=\sum_m\alpha_{H-1}(m)$, giving
\begin{align}
  \gamma_t(m)&=\frac{\alpha_t(m)\beta_t(m)}{Z},\\
  \xi_t(m,m')&=\frac{\alpha_t(m)B(m'\mid m,u_t)
    E(y_{t+1}\mid m',u_{t+1})\beta_{t+1}(m')}{Z}.
\end{align}
These posteriors give the expected transition and emission counts.
Each count sums the posterior probability of the corresponding memory state
or transition over matching trajectory steps:
\begin{align}
  C^B_{m,u}(m')
    &=\sum_{i=1}^{N}\sum_{t=1}^{H-2}\mathbf{1}\{u_t^{(i)}=u\}\,
      \xi_t^{(i)}(m,m'),\\
  C^q_{m,u}(y)
    &=\sum_{i=1}^{N}\sum_{t=1}^{H-1}\mathbf{1}\{u_t^{(i)}=u,\,
      y_t^{q,(i)}=y\}\,\gamma_t^{(i)}(m),
      \qquad q\in\{O,R\},
\end{align}
where $y^O_t=o_{t+1}$ and $y^R_t=r_{t+1}$.
The M-step maximizes the expected complete-data log-likelihood, keeping
the posterior probabilities from the E-step fixed.
For our tabular model, the update is obtained in closed form by normalizing
the expected counts. For any row of $B$, $E^O$ or $E^R$, with corresponding
counts $C$ and possible outcomes $\mathcal X$, we add a pseudocount
$\epsilon>0$ and use
\begin{equation}
  p^{\mathrm{new}}(x)
  =\frac{C(x)+\epsilon}{\sum_{\bar x\in\mathcal X}C(\bar x)
      +\epsilon|\mathcal X|}.
\end{equation}
The pseudocount $\epsilon>0$ corresponds to a symmetric Dirichlet prior
with parameter $1+\epsilon$, keeps probabilities positive, and makes
the update well-defined for zero-count rows.

\subsection{Memoryless policy iteration}\label{app:mpi}

MPI~\citep{Zuijlen2025} improves a deterministic memoryless policy
one stage at a time while holding the remaining policy fixed.
For a fixed policy $\pi$, let $V_t^\pi(s,o)$ be its expected remaining
return, with $V_H^\pi=0$. The value of choosing action $a$ before
following $\pi$ is
\begin{equation}
  Q_t^\pi(s,a)
  =r(s,a)+\sum_{s',o'}P(s'\mid s,a)Z(o'\mid s',a)
      V_{t+1}^\pi(s',o'),
\end{equation}
where $V_t^\pi(s,o)=Q_t^\pi(s,\pi_t(o))$ for $t\geq1$.
A forward pass computes the state--observation occupancy. Normalizing
over states gives $\alpha_t^\pi(s\mid o)=\Pr^\pi(S_t=s\mid O_t=o)$
at reachable observations. MPI chooses the action with the highest
expected return under this distribution:
\begin{equation}
  \pi_t^+(o)\in\operatorname*{argmax}_a
    \sum_s\alpha_t^\pi(s\mid o)Q_t^\pi(s,a).
  \label{eq:app-mpi-update}
\end{equation}
At $t=0$, the same maximization uses $b_0$ without conditioning on
an observation; unreachable observations do not affect the return.
Changing stage $t$ leaves
its occupancy and the later policy fixed. The maximization therefore
cannot reduce the conditional return at any reachable observation, giving
$J(\pi^+)\geq J(\pi)$. Updates proceed one stage at a time in forward
and backward sweeps, refreshing the affected occupancies or continuation
values before the next update. We retain the current action
when its value is within $10^{-12}$ of the maximum and stop after a full
sweep leaves the controller unchanged.
Applying MPI to the augmented POMDP of Section~\ref{sec:memory-pi}
gives the policy-iteration step used in MAPO.

\section{Experimental details}\label{app:setup}

\paragraph{Benchmark suite.}
We report all 22 benchmarks, using finite-horizon, undiscounted versions
of 18 domains from Cassandra's repository~\citep{CassandraPOMDPs},
Tiger~\citep{Cassandra1994}, and adaptations of T-maze~\citep{Bakker2001}
and RockSample(4,4)/(5,4)~\citep{Smith2004}.
Table~\ref{tab:benchmark-details} summarizes the tasks, model dimensions,
and horizons. Linked benchmark names lead to the corresponding source
model files in Cassandra's repository. Dimensions refer to the models
used in our experiments, including any terminal states, before memory
augmentation or the stage augmentation used for SAYNT.

\begin{table}[!htbp]
  \centering
  \caption{Benchmark tasks and dimensions: $|\mathcal S|$ states,
    $|\mathcal A|$ actions, $|\mathcal O|$ observations, and horizon $H$.
    Linked names refer to source models from Cassandra's repository.
    Tiger, T-maze, and RockSample are adapted from \citet{Cassandra1994},
    \citet{Bakker2001}, and \citet{Smith2004}, respectively.}
  \label{tab:benchmark-details}
  \scriptsize
  \setlength{\tabcolsep}{2pt}
  \renewcommand{\arraystretch}{1.15}
  \begin{minipage}[t]{0.49\linewidth}
    \begin{tabular}[t]{@{}>{\raggedright\arraybackslash}p{0.23\linewidth}>{\raggedright\arraybackslash}p{0.40\linewidth}rrrr@{}}
      \toprule
      Benchmark & Task & $|\mathcal S|$ & $|\mathcal A|$ & $|\mathcal O|$ & $H$ \\
      \midrule
      \href{https://www.pomdp.org/examples/1d.POMDP}{1d}
        & One-dimensional maze & 4 & 2 & 2 & 12 \\
      \href{https://www.pomdp.org/examples/1d.noisy.POMDP}{1d noisy}
        & Maze with stochastic movement & 4 & 2 & 2 & 12 \\
      \href{https://www.pomdp.org/examples/4x3.95.POMDP}{4x3}
        & Grid navigation with rewards and penalties & 11 & 4 & 6 & 20 \\
      \href{https://www.pomdp.org/examples/4x4.95.POMDP}{4x4}
        & Grid navigation with limited observations & 16 & 4 & 2 & 20 \\
      \href{https://www.pomdp.org/examples/4x5x2.95.POMDP.gz}{4x5x2}
        & Two-floor navigation & 39 & 4 & 4 & 30 \\
      \href{https://www.pomdp.org/examples/aloha.10.POMDP.gz}{Aloha10}
        & Slotted Aloha channel access & 30 & 9 & 3 & 30 \\
      \href{https://www.pomdp.org/examples/bridge-repair.POMDP.gz}{Bridge repair}
        & Bridge maintenance and inspection & 5 & 12 & 5 & 20 \\
      \href{https://www.pomdp.org/examples/cheese.95.POMDP}{Cheese}
        & Finding cheese in a maze & 11 & 4 & 7 & 20 \\
      \href{https://www.pomdp.org/examples/hallway.POMDP.gz}{Hallway}
        & Hallway navigation and localization & 60 & 5 & 21 & 30 \\
      \href{https://www.pomdp.org/examples/hallway2.POMDP.gz}{Hallway2}
        & Larger hallway navigation task & 92 & 5 & 17 & 30 \\
      \href{https://www.pomdp.org/examples/line4-2goals.POMDP}{Line4 two goals}
        & Line with a goal at each end & 4 & 2 & 1 & 12 \\
      \bottomrule
    \end{tabular}
  \end{minipage}\hfill
  \begin{minipage}[t]{0.49\linewidth}
    \begin{tabular}[t]{@{}>{\raggedright\arraybackslash}p{0.23\linewidth}>{\raggedright\arraybackslash}p{0.40\linewidth}rrrr@{}}
      \toprule
      Benchmark & Task & $|\mathcal S|$ & $|\mathcal A|$ & $|\mathcal O|$ & $H$ \\
      \midrule
      \href{https://www.pomdp.org/examples/milos-aaai97.POMDP.gz}{Milos}
        & Maze navigation & 20 & 6 & 8 & 30 \\
      \href{https://www.pomdp.org/examples/mini-hall2.POMDP}{Mini hall 2}
        & Small hallway navigation task & 13 & 3 & 9 & 20 \\
      \href{https://www.pomdp.org/examples/mit.POMDP.gz}{MIT}
        & Building-floor navigation & 204 & 4 & 28 & 30 \\
      \href{https://www.pomdp.org/examples/parr95.95.POMDP}{Parr95}
        & Synthetic task with aliased states & 7 & 3 & 6 & 20 \\
      \href{https://www.pomdp.org/examples/shuttle.95.POMDP}{Shuttle}
        & Shuttle navigation and docking & 8 & 3 & 5 & 20 \\
      Tiger
        & Listen, then choose a door & 2 & 3 & 2 & 8 \\
      \href{https://www.pomdp.org/examples/stand-tiger.95.POMDP}{Stand-Tiger}
        & Tiger with a stand-up action & 4 & 4 & 4 & 8 \\
      \href{https://www.pomdp.org/examples/tiger-grid.POMDP.gz}{Tiger grid}
        & Tiger-style grid navigation & 36 & 5 & 17 & 30 \\
      T-maze
        & Remember a cue to choose a turn & 28 & 3 & 4 & 15 \\
      RS(4,4)
        & Sense and sample four rocks on a $4\times4$ grid & 257 & 9 & 3 & 20 \\
      RS(5,4)
        & Sense and sample four rocks on a $5\times5$ grid & 401 & 9 & 3 & 23 \\
      \bottomrule
    \end{tabular}
  \end{minipage}
\end{table}

\paragraph{Implementation and search.}
Each MAPO run uses one core and one numerical-library thread of an AMD
EPYC 9R14. Each round samples
$\max(2|\mathcal S|M,8|\mathcal O||\mathcal A|)$ trajectories, rounded
up to a multiple of 100 and clipped to $[400,4000]$. Exploration replaces
the action uniformly with probability 0.4 and keeps the memory update.
MAPO starts from the best of 300 randomly initialized memoryless
controllers improved by policy iteration. We run four EM fits per round,
each with at most 100 iterations, relative likelihood tolerance
$10^{-5}$ and pseudocount 0.1. Initially, the tables in \eqref{eq:predictive-tables} are initialized
independently for each fit from uniformly sampled memory labels. In later
rounds, one fit starts from the fitted tables associated with the best
EM-derived controller, while the other three are initialized independently
in the same way.
We charge all pipeline CPU time, including initialization, and only
controllers completed by the cutoff are eligible.

\paragraph{Solver comparison.}
MAPO and the random-initialization baseline allocate $B/2$ to each
$M\in\{2,4,8,16\}$ and then continue the best two to $B$. FiVI and SAYNT
receive the same total of $3B$, with $B=150$ CPU seconds, or 600 for
Hallway, MIT and RockSample. Thus, the total allowance per run is
450 CPU seconds, or 1,800 for those four benchmarks. For return
comparisons and table boldface, values $J_1$ and $J_2$ are treated as
tied when $|J_1-J_2|\leq10^{-3}\max(1,|J_1|,|J_2|)$.

Figure~\ref{fig:benchmark-anytime} uses one fixed memory size per benchmark. Each panel ends at the earliest cutoff among the eight MAPO and random-initialization runs (two methods,
four seeds). The displayed windows end at 150 CPU seconds for Tiger
grid, 600 for Hallway, and 75 for T-maze and 4x5x2. A run's cutoff is
$B/2$ or $B$, depending on whether its memory size is retained after the
first selection stage. FiVI and SAYNT are shown over the same displayed
window, which is shorter than the full $3B$ solver allowance.

\paragraph{Baselines and timing.}
For FiVI, we use our fork of the authors'
ConstrainedPlanningToolbox,\footnote{\url{https://github.com/oiver12/ConstrainedPlanningToolbox}}
which corrects initialization and stopping and adds sparse input,
deadlines and checkpoints. Bounds and vector counts refer to the last
completed sweep, with bounds evaluated at the initial belief. Solver CPU
time excludes model loading, checkpoint output and reporting.

\paragraph{SAYNT.}
We run the authors' CAV~2023 artifact of
SAYNT~\citep{Andriushchenko2026}.\footnote{\url{https://zenodo.org/records/7877354}}
For finite horizons, we add the current stage to the state and
observation, so the controller knows how many steps remain. Because the
implementation expects positive rewards, we add
$c=\max(0,1-\min_{s,a}r(s,a))$ to every step reward and pad episodes
that end early with dummy transitions receiving only $c$. Every policy
thus gains exactly $Hc$, which we subtract from reported returns, so
the original objective is preserved.

\paragraph{Policy storage.}\label{app:policy-storage}
Tables~\ref{tab:benchmarks} and~\ref{tab:navigation} report the space needed to store the numerical
entries of each policy ($1$ kB $=1000$ bytes).
For MAPO and the policy-iteration baselines, these are the action and
memory-update entries, stored as 8-bit unsigned integers. FiVI stores alpha vectors,
each with one 64-bit floating-point value per state and a 32-bit integer
action index; storage sums the vectors across all stages.
SAYNT stores the action and memory-update rules with their
stage and observation labels as 32-bit integers.
We exclude file overhead and the POMDP model.

\paragraph{Initialization evaluation.}
Figure~\ref{fig:init-single} compares the first EM-derived and the first random
controller, both after policy iteration, and Figure~\ref{fig:init-equal-compute} uses
the best controller completed within 75 CPU seconds per memory size. The
memoryless reference is the best random $M=1$ controller over four seeds.
We exclude 4$\times$4, Bridge repair and Line4 two goals from the
normalized aggregate, since their best improvement is at most
$10^{-3}\max(1,|J_{\mathrm{best}}|)$. The remaining 19 benchmarks have
equal weight, split equally over seeds, and scores are not clipped.
Table~\ref{tab:benchmarks} retains all 22.

\paragraph{Navigation.}\label{app:navigation-definition}
Following \citet[Section~2.2]{Kurniawati2022}, the state is the robot's
cell on a $W\times W$ grid, plus an absorbing terminal state.
Coordinates are zero-based and the known start is $(1,1)$.
The robot moves north, south, east or west, succeeding with
probability 0.8 and slipping to each perpendicular side with probability
0.1. Moves off the grid leave it in place.
Each move costs 1, plus 10 on a traversable hazard. Entering the goal
gives 100 and ends the episode, and we maximize the undiscounted return
over $H$ moves. Observations combine two noisy Manhattan-distance
readings and a goal signal, with conditionally independent channels.
Each beacon correctly reports its distance up to range $k$, or ``out of
range'', with probability 0.95. In range, the remaining probability is
shared equally among valid neighboring distances, including ``out of
range'' at distance $k$. Out of range, it is split equally between
readings $k$ and $k-1$. The goal signal is flipped with probability 0.01.

The main instance has $W=20$, $H=76$, goal $(19,19)$, beacons
$(2,19)$ and $(19,1)$, $k=3$ and 48 fixed hazard cells.
The $k=1$ variant changes only the beacon range.
The smaller instance has $W=16$, $H=60$, goal $(15,15)$, beacons
$(2,15)$ and $(15,1)$, $k=3$ and 31 hazards (layout seed 0).
Exact layouts are provided with the code.
Both searches use $M=4$ and 600 CPU seconds per run.
Figure~\ref{fig:navigation} uses $W=20$ and $k=3$, and its occupation
maps show expected visits before termination, normalized to sum to one.

\raggedbottom
\section{Additional results}

\subsection{Distractor T-maze}\label{app:predictive-limitations}\label{app:distractor-tmaze}
\enlargethispage{2\baselineskip}

The agent sees a cue indicating whether to turn left or right at a
T-junction, then travels down a corridor where the cue is no longer visible.
To choose the correct turn at the junction, it must remember the cue.
After the first move, it observes both the cue bit $C$ and an independent
distractor bit $D$.
The distractor $D$ reappears alone as an observation along the corridor,
whereas $C$ never reappears and must be remembered to choose the correct
turn at the junction. We vary the number $K$ of distractor repetitions.
Correct/wrong junction turns yield $+4/-4$;
early turns yield $-0.1$. Forward moves are free before the junction
and cost 0.1 there.
For each $K$, we fit $M=2$ controllers in 30 runs using 4{,}000
trajectories from a cue-retaining controller with 10\% random actions.
At the junction, we label memory by the bit with higher mutual information
(with a gap above 0.05 bits), or ``neither''.
Repeated distractors divert memory from the useful cue, and policy iteration does
not recover the cue-retaining return (Figure~\ref{fig:app-distractor-tmaze}).

\begingroup
\setlength{\intextsep}{4pt}
\begin{figure}[H]
  \centering
  \input{figures/latex/distractor}
  \caption{Distractor T-maze ($M=2$): \protect\subfigref{fig:distractor-information} stored information;
    \protect\subfigref{fig:distractor-return} median exact return after policy iteration and cue-retaining reference
    (dotted).}
  \label{fig:app-distractor-tmaze}
\end{figure}
\endgroup

\end{document}